\documentclass[11pt]{article}
\usepackage[margin=1in]{geometry}
\usepackage{mathtools,amssymb,amsthm}
\usepackage{tikz}
\usepackage{subcaption}
\usepackage{natbib}
\usepackage{microtype}
\usepackage[hidelinks]{hyperref}
\allowdisplaybreaks
\newtheorem{theorem}{Theorem}
\newtheorem{lemma}{Lemma}

\newcommand{\size}[1]{\ensuremath{|#1|}}
\newcommand{\ceil}[1]{\ensuremath{\lceil#1\rceil}}
\newcommand{\lrc}[1]{\ensuremath{\{#1\}}}
\newcommand{\lrB}[1]{\ensuremath{\left[#1\right]}}
\newcommand{\lrC}[1]{\ensuremath{\left\{#1\right\}}}
\def\I{\mathcal{I}}
\def\K{\mathcal{K}}
\def\O{\mathcal{O}}
\def\R{\mathcal{R}}
\def\OPT{\mathrm{opt}}
\newcommand{\fee}{\phi}

\definecolor{bccInk}{HTML}{263445}
\definecolor{bccTeal}{HTML}{0B8F83}
\definecolor{bccBlue}{HTML}{285FC6}
\definecolor{bccGray}{HTML}{8C9AAF}
\definecolor{bccRed}{HTML}{BA5558}
\tikzset{
  bcc label/.style={font=\footnotesize,text=bccInk,inner sep=1pt},
  bcc new representative/.style={circle,draw=white,line width=.35pt,fill=bccBlue,minimum size=5.8pt,inner sep=0pt},
  bcc facility/.style={rectangle,rounded corners=.5pt,draw=white,line width=.3pt,fill=bccTeal,minimum size=6.5pt,inner sep=0pt}
}

\title{Constant-Factor Approximations for Capacitated-Cable Facility Location with Multiple Cable Types}
\author{Jingyang Zhao\thanks{Kyung Hee University. Email: \texttt{jingyangzhao1020@gmail.com}.}
\and
Mingyu Xiao\thanks{University of Electronic Science and Technology of China. Email: \texttt{myxiao@uestc.edu.cn}.}}
\date{}

\begin{document}
\maketitle
\begin{abstract}
We study capacitated-cable facility location with multiple cable types on a metric network. The goal is to select facilities and install cables on network edges to route all client demands to open facilities at minimum total facility opening and cable cost. Each cable type has a capacity and a cost per unit length, and clients may share cable capacity. We develop a randomized polynomial-time reduction to weighted facility location with penalties, yielding the first constant-factor approximation for this problem. The reduction also yields a constant-factor approximation when the open facilities must form an independent set of a matroid. Moreover, by a simple adaptation of the reduction, we show that the more general buy-at-bulk facility location problem with a common nondecreasing subadditive cost function admits constant-factor approximations, both with and without a matroid constraint.
\end{abstract}

\section{Introduction}
\label{sec:introduction}
Facility location (FL) and buy-at-bulk network design (BBND) address two related decisions in the planning of distribution and communication networks. The FL selects facilities to serve clients, taking into account opening and connection costs. The BBND determines how to install capacity on a network to carry demands. A combined model selects facilities and installs cables together, allowing clients to share cable capacity on common links \citep{journal:ravi:OR:06,conference:soraya:ISCO:20}. For example, optical access networks connect clients to switching facilities through shared cables \citep{journal:arulselvan:IJOC:17,journal:friggstad:ALG:19}.

In the capacitated-cable FL (CCFL) of \citet{journal:ravi:OR:06}, facilities have unlimited capacity, and each edge may have any number of cables of a single type. A solution selects facilities and routes all client demands to them over the installed cables. The objective is to minimize the total facility opening and cable installation cost.
In this paper, we study the CCFL with $K$ cable types (CCFL-$K$), which extends the CCFL by allowing multiple cable types. 

An input instance of the CCFL-$K$ is $\I=(G,l,U,J,d,\fee,\K)$. The graph $G=(V,E)$ is undirected and complete, and $l:V\times V\to\mathbb{Q}_{\ge0}$ is a metric. We use $l_e=l(v,w)$ for the length of edge $e=vw$. The nonempty sets $U,J\subseteq V$ contain the candidate facilities and clients, respectively; a node may be both a candidate facility and a client. Each facility $i\in U$ has opening cost $\fee_i\in\mathbb{Q}_{\ge0}$, and each client $j\in J$ has demand $d_j\in\mathbb{Z}_{>0}$, where $\fee=(\fee_i)_{i\in U}$ and $d=(d_j)_{j\in J}$.
The cable menu is $\K=\{(u_r,\sigma_r):1\le r\le K\}$, where $K\in\mathbb{Z}_{>0}$ is part of the input, and type $r$ has capacity $u_r\in\mathbb{Z}_{>0}$ and cost per unit length $\sigma_r\in\mathbb{Q}_{>0}$; a copy on edge $e$ costs $l_e\sigma_r$. A solution opens a set $O\subseteq U$ of facilities and installs any number of copies of each cable type on each edge. It routes all demand to the open facilities, subject to the installed capacity on each edge. Facilities have unlimited capacity. If $x_e\in\mathbb{R}_{\ge0}$ is the total demand on edge $e$ and $k_{e,r}\in\mathbb{Z}_{\ge0}$ is the number of type-$r$ cables installed there, then $\sum_{r=1}^K k_{e,r}u_r\ge x_e$. The objective is to minimize the sum of facility opening and cable costs $\fee(O)+\sum_{e\in E}l_e\sum_{r=1}^K k_{e,r}\sigma_r$, where $\fee(O)=\sum_{i\in O}\fee_i$.

In the splittable setting, a client's demand may be routed along multiple paths to open facilities. In the unsplittable setting, each client's entire demand must follow one path to an open facility. In both settings, multiple cables on an edge may jointly carry a client's demand.

For the CCFL-$K$ with unit demands, \citet{conference:ravi:IPCO:02} obtained an $\O(K)$-approximation. 
When cable types satisfy economies of scale (larger cables have higher costs per unit length but lower costs per unit of capacity) and demands are unsplittable, \citet{journal:friggstad:ALG:19} developed an $\O(K)$-approximation for the CCFL-$K$ by establishing an integrality gap of at most $\O(K)$ for a related linear programming (LP) formulation. They also obtained an LP-based $\O(1)$-approximation for a variant in which the open facilities must be connected by a separate network of unlimited-capacity cables \citep[see also][]{journal:bley:DAM:16}.
\citet{journal:meyerson:SICOMP:08} obtained a randomized $\O(\log\size{J})$-approximation for the CCFL-$K$, even when the available cable types differ across edges. Their result follows from an $\O(\log\size{J})$-approximation for the more general cost-distance problem. For cost-distance, \citet{journal:chuzhoy:TALG:08} later proved that no deterministic $o(\log\log\size{V})$-approximation exists unless $\mathrm{NP}\subseteq\mathrm{DTIME}(N^{\O(\log\log\log N)})$, where $N$ is the input size of the cost-distance instance.

Recently, \citet{conference:nematollahi:WAOA:26} obtained a polynomial-time approximation scheme (PTAS) for the CCFL-$K$ on trees in the splittable setting. Their result also applies to the more general buy-at-bulk FL (BBFL), which allows a common nondecreasing subadditive cost function $h$, where $h(x+y)\le h(x)+h(y)$ for $x,y\in\mathbb{R}_{\ge0}$.
Moreover, when all facility opening costs are zero, we can open all facilities and contract them to one sink, reducing the CCFL-$K$ to the single-sink buy-at-bulk (SSBD), for which $\O(1)$-approximations are known \citep{journal:guha:SICOMP:09,conference:talwar:IPCO:02,journal:gupta:JACM:07,journal:jothi:JDALG:09,journal:grandoni:MOR:11,journal:goel:TOC:12}. 
However, whether the CCFL-$K$ admits an $\O(1)$-approximation remained open.

\subsection{Our Results}
\label{sec:results}
Our main result is a randomized polynomial-time reduction from the CCFL-$K$ to the weighted FL with penalties (WFLP). Using a $1.488$-approximation for the WFLP \citep{conference:byrka:WAOA:21}, the reduction yields a $174$-approximation for the CCFL-$K$.
When the open facilities must form an independent set of a matroid, the WFLP admits a $24$-approximation \citep{journal:swamy:TALG:16}, and via this result, our reduction yields a $2784$-approximation for the CCFL-$K$ under the same matroid constraint.
Our results also extend to the BBFL, yielding approximation ratios of $174+\varepsilon$ and $2784+\varepsilon$ without and with a matroid constraint, respectively, for any fixed $\varepsilon>0$. All algorithms return unsplittable routings, and their guarantees hold against the optimum in the splittable setting.

\subsection{Related Work}
\label{sec:related}

Unless stated otherwise, the problems discussed below are on general metrics.

\paragraph{Buy-at-bulk network design.}
The BBND seeks a minimum-cost network to route demands between $p$ specified pairs of nodes using a common cable menu $\K$. A randomized $\O(\log\size{V})$-approximation follows from tree embeddings \citep{conference:awerbuch:FOCS:97,journal:fakcharoenphol:JCSS:04}. \citet{conference:gortz:APPROX:06} showed that, in the unsplittable setting and for any fixed $\varepsilon>0$, even the case of one cable type admits no $\O(\log^{\frac{1}{4}-\varepsilon}\size{V})$-approximation unless $\mathrm{NP}\subseteq\mathrm{ZPTIME}(N^{\operatorname{polylog}N})$, where $N$ is the input size of the BBND instance.
On general graphs, when edges and nodes may have different cable menus, \citet{journal:chekuri:SICOMP:10} obtain an $\O(\log^4 p)$-approximation.

\paragraph{Rent-or-buy network design.}
The rent-or-buy network design (RRND) seeks a minimum-cost routing of demands between specified pairs of nodes. For a threshold $M>0$, an edge $e$ carrying load $x_e$ costs $l_e\min\{x_e,M\}$: capacity is rented at cost $l_e$ per unit or bought without limit at cost $Ml_e$. For multiple demand pairs, \citet{conference:kumar:FOCS:02} obtained the first $\O(1)$-approximation. The approximation ratio was later improved to $12$ \citep{journal:gupta:JACM:07}, $6.828$ \citep{journal:becchetti:TALG:07}, and $5$ \citep{journal:fleischer:SICOMP:10}. For the single-sink case, where all demands share a destination, a randomized approximation ratio of $2.8$ \citep{journal:eisenbrand:JCSS:10,journal:goel:TOC:12} is known.

\paragraph{Weighted facility location with penalties.}
The WFLP generalizes (uncapacitated) FL by allowing a penalty for each unserved client. 
\citet{conference:byrka:WAOA:21} obtain a $1.488$-approximation for the WFLP and reduce the concave connection cost FL (NCC-FL) to it. In the NCC-FL, each client's connection cost is a nondecreasing concave function of its distance to an open facility. For the version of the WFLP in which the open facilities must form an independent set of a given matroid, \citet{journal:swamy:TALG:16} obtain a $24$-approximation. Such a constraint can limit the number of open facilities in each of several disjoint regions. Combining the NCC-FL reduction with this result yields a $24$-approximation for the NCC-FL under a matroid constraint.

\section{Preliminaries}
\label{sec:preliminaries}
Let $\I=(G,l,U,J,d,\fee,\K)$ denote an instance of the CCFL-$K$: $G=(V,E)$ is a complete graph with metric edge lengths $l$; $U$ and $J$ are the sets of facilities and clients; $d$ and $\fee$ are the vectors of demands and opening costs; and $\K$ is the cable menu. 
Let $d_{\rm min}=\min_{j\in J}d_j$ be the smallest client demand and $D=\sum_{j\in J}d_j$ be the total demand.
A routing $\R$ to a facility set $O$ assigns each client $j$ to paths from $j$ to facilities in $O$, together with a nonnegative demand on each path, such that these demands sum to $d_j$. The routing is unsplittable if each client assigns its entire demand to one path. The load $x_e(\R)$ on an edge $e$ is the total demand assigned to paths containing $e$. We may assume that each path is simple and ends at its first open facility, since removing cycles cannot increase edge loads and facilities have unlimited capacity. Thus $x_e(\R)\le D$ for every edge, and each positive load of an unsplittable routing is at least $d_{\rm min}$. 

For $t\in\mathbb{Z}_{>0}$, let $[t]=\{1,2,\ldots,t\}$.
For a nonempty set $S\subseteq V$, let $l(v,S)=\min_{s\in S}l(v,s)$, and let $l(v,\varnothing)=\infty$. For a forest $F$, let $V(F)$ and $E(F)$ be its node and edge sets, and let $l(F)=\sum_{e\in E(F)}l_e$ be its total length.

\subsection{Reduction to Concave Costs}
\label{sec:concave}
As in BBND \citep{journal:meyerson:SICOMP:08,journal:friggstad:ALG:19}, the cable costs can be reduced to a nonnegative, nondecreasing piecewise-linear concave cost function $g$, with at most a factor of two loss in the approximation guarantee. We further require $g(0)=0$.

For a load $x\ge0$, let $h(x)=\min\{\sum_{r\in[K]}\sigma_r z_r:\sum_{r\in[K]}u_r z_r\ge x,\ z\in\mathbb{Z}_{\ge0}^K\}$ be the minimum cable cost per unit length, so the minimum cable cost for carrying load $x$ on edge $e$ is $l_eh(x)$.

\begin{lemma}\label{lem:cable-reduction}
There exists an $\O(K\log K)$-time algorithm that constructs a nondecreasing piecewise-linear concave function $g$ with $g(0)=0$ and $g(x)\le2h(x)$ for $x\ge0$. Moreover, $\min_{r\in[K]}\sigma_r\ceil{\frac{x}{u_r}}\le g(x)$ for $x\ge d_{\rm min}$.
\end{lemma}
\begin{proof}
We adapt the construction of \citet{journal:friggstad:ALG:19}.
Let $s_0=\min_{r\in[K]}\sigma_r(\frac{1}{d_{\rm min}}+\frac{1}{u_r})$ and $g(x)=\min\lrc{s_0x,\ \min_{r\in[K]}\sigma_r(1+\frac{x}{u_r})}$.
The function $g$ is nondecreasing, concave, and piecewise linear, with $g(0)=0$. Thus it is subadditive. Since $g(u_r)\le\sigma_r(1+\frac{u_r}{u_r})=2\sigma_r$ for each $r\in[K]$, any purchase $(z_1,\ldots,z_K)$ covering $x$ satisfies $g(x)\le g(\sum_r z_ru_r)\le\sum_r z_rg(u_r)\le2\sum_r z_r\sigma_r$, so $g(x)\le2h(x)$.

For $x\ge d_{\rm min}$ and each $r\in[K]$, we have $\sigma_r(1+\frac{x}{u_r})\le x\sigma_r(\frac{1}{d_{\rm min}}+\frac{1}{u_r})$. By the choice of $s_0$, we have $\min_{r\in[K]}\sigma_r(1+\frac{x}{u_r})\le s_0x$. Thus $g(x)=\min_{r\in[K]}\sigma_r(1+\frac{x}{u_r})\ge\min_{r\in[K]}\sigma_r\ceil{\frac{x}{u_r}}$ for $x\ge d_{\rm min}$.

Finally, after sorting its $K+1$ lines by slope, we can construct $g$ in $\O(K\log K)$ time.
\end{proof}

\begin{figure}[!t]
\centering
\caption{Construction of $g$ for two cable types with $(u_1,\sigma_1)=(2,3)$ and $(u_2,\sigma_2)=(8,6)$, and $d_{\rm min}=2$.}
\label{fig:concave}
\begin{tikzpicture}[x=.65cm,y=.25cm]
  \draw[bccGray!45,thin] (0,3)--(12,3) (0,6)--(12,6) (0,9)--(12,9) (0,12)--(12,12) (0,15)--(12,15);
  \draw[bccInk,->] (0,0)--(12.8,0) node[right,font=\footnotesize] {$x$};
  \draw[bccInk,->] (0,0)--(0,16.2) node[above,font=\footnotesize] {cost};
  \draw[bccInk] (2,0)--(2,-.35) node[below,font=\footnotesize] {$d_{\rm min}=2$};
  \foreach \x in {4,8,12}{\draw[bccInk] (\x,0)--(\x,-.35) node[below,font=\footnotesize] {$\x$};}
  \foreach \y in {3,6,9,12,15}{\draw[bccInk] (0,\y)--(-.13,\y) node[left,font=\footnotesize] {$\y$};}
  \draw[bccInk!65,line width=1.05pt] (0,3)--(2,3) (2,6)--(8,6) (8,9)--(10,9) (10,12)--(12,12);
  \foreach \x/\y in {0/3,2/6,8/9,10/12}{\draw[bccInk!65,fill=white] (\x,\y) circle[radius=1.2pt];}
  \foreach \x/\y in {0/0,2/3,8/6,10/9,12/12}{\fill[bccInk!65] (\x,\y) circle[radius=1.2pt];}
  \draw[bccRed,line width=1.35pt] (0,0)--(2,6)--(4,9)--(12,15);
  \foreach \x/\y in {2/6,4/9}{\fill[bccRed] (\x,\y) circle[radius=1.5pt];}
  \draw[bccRed,densely dashed,thin] (2,0)--(2,6);
  \node[bcc label,anchor=west,text=bccRed] at (10.4,15.2) {$g(x)$};
  \node[bcc label,anchor=west,text=bccInk!65] at (10.2,10.4) {$h(x)$};
\end{tikzpicture}
\end{figure}
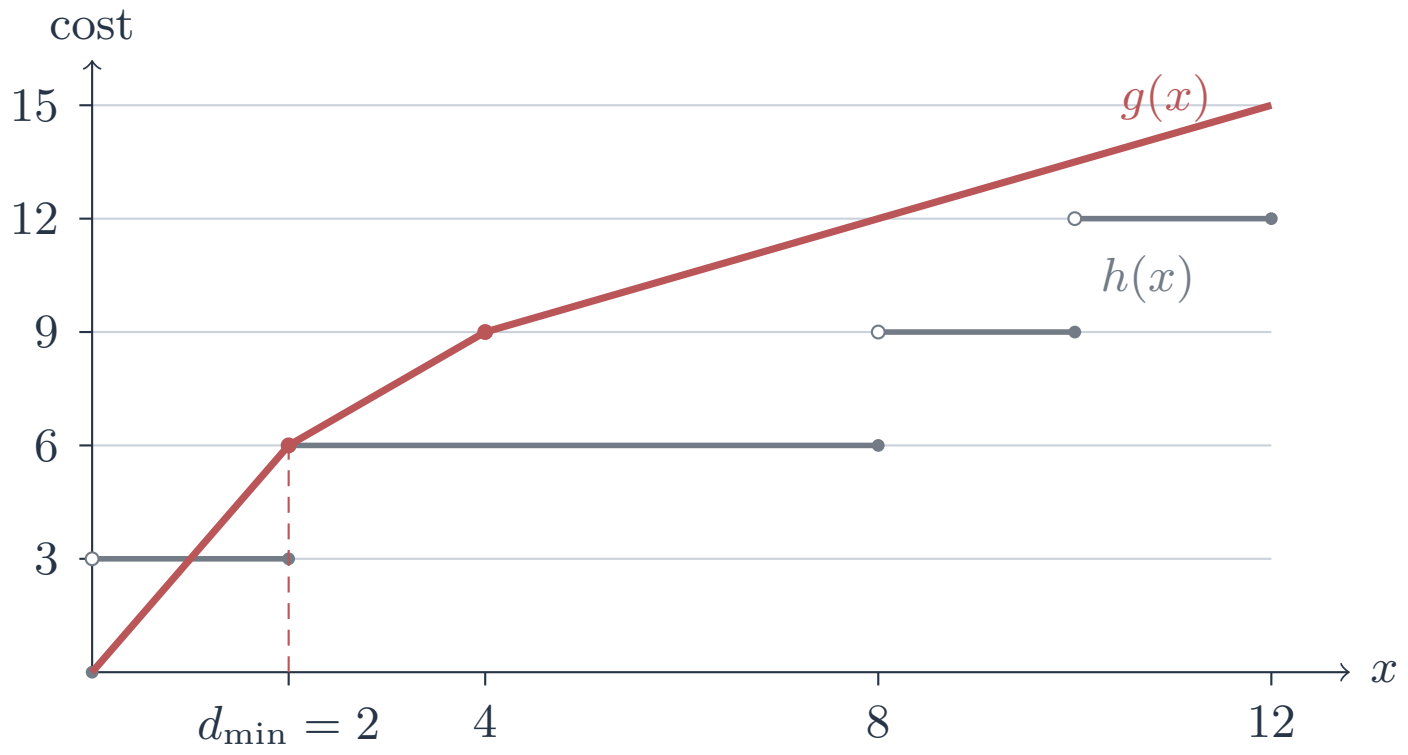

An illustration of the construction of $g$ is shown in Figure~\ref{fig:concave}.

We call the resulting problem the concave-cost problem: a routing $\R$ has network cost $C_g(\R)=\sum_{e\in E}l_eg(x_e(\R))$, and the objective is to minimize $\fee(O)+C_g(\R)$. In the CCFL-$K$, the minimum cable cost for $\R$ is $C_h(\R)=\sum_{e\in E}l_eh(x_e(\R))$. For a nonempty facility set $O$, let $\OPT_g(O)$ and $\OPT_h(O)$ be the minimum network costs of a splittable routing to $O$ under $g$ and $h$, respectively.

We focus on unsplittable routings: every positive edge load $x_e$ is at least $d_{\rm min}$, so Lemma~\ref{lem:cable-reduction} ensures that cables for edge $e$ can be purchased at cost at most $l_eg(x_e)$. The following lemma shows that the concave-cost problem admits an optimal unsplittable routing. 

\begin{lemma}[\citealp{conference:andrews:FOCS:98}]\label{lem:unsplittable-opt}
For any fixed nonempty set of open facilities and any nondecreasing concave cost function $g$ with $g(0)=0$, the minimum network cost can be attained by an unsplittable routing on a forest with one facility per component, even when demands are allowed to be split.
\end{lemma}
\begin{proof}
The proof is given in Section~\ref{app:unsplittable-opt}.
\end{proof}

By Lemma~\ref{lem:cable-reduction}, a $\rho$-approximation for the concave-cost problem that outputs an unsplittable routing yields a $2\rho$-approximation for the CCFL-$K$.
The approximation guarantee holds even when demands are allowed to be split. We next reduce the concave-cost problem to the WFLP.

\section{Reduction to Weighted Facility Location with Penalties}
\label{sec:network}

To solve the concave-cost problem, our algorithm combines the construction of \citet{journal:goel:TOC:12} with the sampling technique of \citet{journal:gupta:JACM:07}. 
We first express the concave network cost in terms of rent-or-buy costs. For each rent-or-buy threshold, we sample clients and construct a tree on the sampled clients. 
The key step is to use these trees to bound the network cost of a routing in terms of the open facilities. 
We then use the resulting bounds to construct an instance of the WFLP, solve it (approximately) to select facilities, and finally construct an unsplittable routing for the selected facilities.

\subsection{Reduction to Rent-or-Buy}
\label{sec:rob-reduction}
In the rent-or-buy model with threshold $M>0$, for each edge $e$ of a routing $\R$ with load $x_e(\R)$, we either rent capacity at cost $l_ex_e(\R)$ or buy unlimited capacity at cost $Ml_e$. Thus the rent-or-buy cost of $\R$ is $C_M(\R)=\sum_{e\in E}l_e\min\{x_e(\R),M\}$. For a nonempty facility set $O$, let $\OPT_M(O)$ be the minimum rent-or-buy cost of a splittable routing to $O$.
Since $g$ is piecewise linear and concave, on $[0,D]$ it can be written as
\begin{equation}\label{eq:rob-representation}
 g(x)=\sum_{i\in[m]}w_i\min\{x,M_i\},\qquad w_i\ge0,
\end{equation}
where $0<M_1<\cdots<M_m\le D$. The weights and thresholds can be obtained from the slopes of $g$.
For every routing $\R$, we have $C_g(\R)=\sum_{i\in[m]}w_i C_{M_i}(\R)$.

With respect to $O$, a \emph{core} is a forest $F$ with node set $V(F)\supseteq O$ and exactly one facility of $O$ per component. Its \emph{rent cost} is $R=\sum_{j\in J}d_jl(j,V(F))$ and its \emph{buy length} is $l(F)$. By connecting each client outside $V(F)$ to a nearest node in $V(F)$, we obtain a routing of rent-or-buy cost at most $R+Ml(F)$. 
A \emph{routing forest} $T$ to $O$ is a forest containing $O\cup J$ with exactly one facility of $O$ per component. Let $\R_T$ be the routing in which each client sends its demand along the unique path to its facility.
For a fixed $\alpha>1$, let $f_1=4\alpha(\alpha+1)$ and $f_2=\frac{4(\alpha+1)}{\alpha-1}$.
The following lemma combines cores for different thresholds into a common routing forest. 

\begin{lemma}[\citealp{journal:goel:TOC:12}]\label{lem:gp}
Given cores $F_i$ with respect to $O$ and their rent costs $R_i$, there exists an $\O(m\size{V}^2+m\log m)$-time algorithm that constructs a routing forest $T$ to $O$ such that
\[
 C_{M_i}(\R_T)\le f_1R_i+f_2M_i l(F_i),\qquad i\in[m].
\]
\end{lemma}
\begin{proof}
The result follows by adapting Lemmas~3.2, 4.2, and 4.3 and Theorem~4.4 of \citet{journal:goel:TOC:12}, which consider a single sink. We can contract $O$ to one sink and apply their construction to the given cores. 
Restoring the facilities then yields the required forest without increasing any rent-or-buy cost. The running time follows from sorting the cores and at most $m+2$ tree-construction steps~\citep{journal:goel:TOC:12}, each taking $\O(\size{V}^2)$ time on the complete graph.
\end{proof}

Using \eqref{eq:rob-representation} and Lemma~\ref{lem:gp}, we obtain
\begin{equation}\label{eq:merging-interface}
 C_g(\R_T)\le\sum_{i\in[m]}w_i\bigl(f_1R_i+f_2M_i l(F_i)\bigr).
\end{equation}

\paragraph{Fixed facilities.} Suppose that $O$ is given. A constant-factor approximation can then be obtained via an $\O(1)$-approximation for single-sink rent-or-buy. 
Specifically, contract $O$ to a sink $s$, use the resulting shortest-path distances, and apply a $\lambda$-approximation for single-sink rent-or-buy at each threshold $M_i$ (e.g., \citealp{journal:gupta:JACM:07}). By Lemma~\ref{lem:unsplittable-opt}, $\OPT_{M_i}(O)$ can be attained by an unsplittable routing. The resulting tree $T_i$ connects every client to $s$. Let $x_e$ be the load on edge $e$ of $T_i$. Since loads do not decrease toward $s$, the edges with $x_e\ge M_i$ and $s$ form a core $F_i$, which need not contain every client. Each client outside $V(F_i)$ reaches $F_i$ along edges with $x_e<M_i$, and its distance to $V(F_i)$ is at most the length of that path. Thus $R_i\le\sum_{e\in E(T_i):x_e<M_i}l_ex_e$ and $M_i l(F_i)=\sum_{e\in E(T_i):x_e\ge M_i}M_i l_e$. 
Since the contraction cannot increase the optimal cost, the approximation guarantee gives
\[
 \mathbb E[R_i+M_i l(F_i)]\le\mathbb E[C_{M_i}(\R_{T_i})]\le\lambda\OPT_{M_i}(O).
\]
Apply Lemma~\ref{lem:gp} to these cores in the contracted metric, and restore the facilities to obtain a routing forest $T$. Then, by \eqref{eq:rob-representation}, \eqref{eq:merging-interface}, and Lemma~\ref{lem:gp},
\[
 \mathbb E[C_g(\R_T)]\le\lambda\max\{f_1,f_2\}\sum_{i\in[m]}w_i\OPT_{M_i}(O)
 \le\lambda\max\{f_1,f_2\}\OPT_g(O).
\]

However, this does not directly yield an $\O(1)$-approximation for the CCFL-$K$, since it does not show how to approximate $\min_{\varnothing\ne O\subseteq U}\{\fee(O)+\sum_{i\in[m]}w_i\OPT_{M_i}(O)\}$. We next construct upper bounds on the rent and buy costs in terms of the open facilities, each of the form $\sum_{j\in J}a_j\min\{l(j,O),b_j\}$, where $a_j\ge0$ and $b_j\in\mathbb{R}_{\ge0}\cup\{\infty\}$ do not depend on $O$.

\subsection{Rent-or-Buy Cost Bounds}
\label{sec:single}
Our construction is inspired by the sampling algorithm of \citet{journal:gupta:JACM:07}, which connects sampled clients to a given sink and then connects the remaining clients to the sampled network. The tree constructed by their algorithm depends on the sink. 
Since we must select the facilities, we instead construct a rooted tree on the sampled clients alone. After the facilities have been selected, each nonroot sampled client can either retain its parent edge in this tree or connect directly to a facility. We show that this bounds the rent and buy costs in terms of $l(j,O)$ for $j\in J$.

Fix a threshold $M>0$ and a sampling parameter $\theta>0$. Independently sample each client $j$ with probability $p_j=\min\{1,\frac{\theta d_j}{M}\}$. Let $S$ be the sampled set. Construct a minimum spanning tree (MST) $H$ on $S$ and root it arbitrarily. For each $j\in S$, let $\tau_j$ be the length of its parent edge, with $\tau_j=\infty$ at the root. No tree is needed if $S=\varnothing$.

Once a nonempty facility set $O$ is selected, a client can reach either a sampled client or a facility, at rent cost $d_j\min\{l(j,S),l(j,O)\}$. A sampled client can use its parent edge or an edge to a nearest facility, paying $M$ per unit length to buy capacity. We therefore define
\begin{equation}\label{eq:sample-costs}
 L_M(O)=\sum_{j\in J}d_j\min\{l(j,O),l(j,S)\},\qquad P_M(O)=M\sum_{j\in S}\min\{l(j,O),\tau_j\}.
\end{equation}

\begin{lemma}\label{lem:sample-construction}
For any fixed nonempty $O$, there exists a polynomial-time algorithm that constructs a core with rent cost $L_M(O)$ and buy length at most $\frac{P_M(O)}{M}$.
\end{lemma}
\begin{proof}
For each sampled client outside $O$, choose the shorter of its parent edge and an edge to a nearest facility; the root uses the latter. Add no edge for a sampled client in $O$. Following the chosen edges either reaches a facility or decreases the depth in $H$. Thus the edges form a core $F$ on $O\cup S$, and $Ml(F)\le P_M(O)$. Its rent cost is $\sum_jd_jl(j,O\cup S)=L_M(O)$.
\end{proof}

\paragraph{Rent and buy bounds.}
The preceding lemma bounds the rent and buy costs in terms of $O$. We next show that, for any fixed $O$ and $\theta$, the expected bounds are at most $\O(1)\OPT_M(O)$. 

Fix any routing forest $T^*$ rooted at $O$. Let $x_e=x_e(\R_{T^*})$ be the load on edge $e$. Let $R^*=\sum_{e:x_e<M}l_ex_e$ and $B^*=\sum_{e:x_e\ge M}l_e$, so $C_M(\R_{T^*})=R^*+MB^*$. We bound the two parts of \eqref{eq:sample-costs} separately.

\begin{lemma}[Rent bound]\label{lem:sample-rent}
It holds that $\mathbb E[L_M(O)]\le 2R^*+\frac{MB^*}{\theta}$.
\end{lemma}
\begin{proof}
Since $L_M(O)$ depends only on $O$ and $S$, our change in the construction of the sampled tree does not affect the sampling analysis of \citet{journal:gupta:JACM:07}. 
Adapting their analysis to the sampling rate $\frac{\theta}{M}$ yields $\mathbb E[L_M(O)]\le2R^*+\frac{2MB^*}{\theta}$.
We prove the slightly stronger bound in Section~\ref{app:sample-rent}.
\end{proof}

\begin{lemma}[Buy bound]\label{lem:sample-buy}
It holds that $\mathbb E[P_M(O)]\le2\theta R^*+2MB^*$.
\end{lemma}
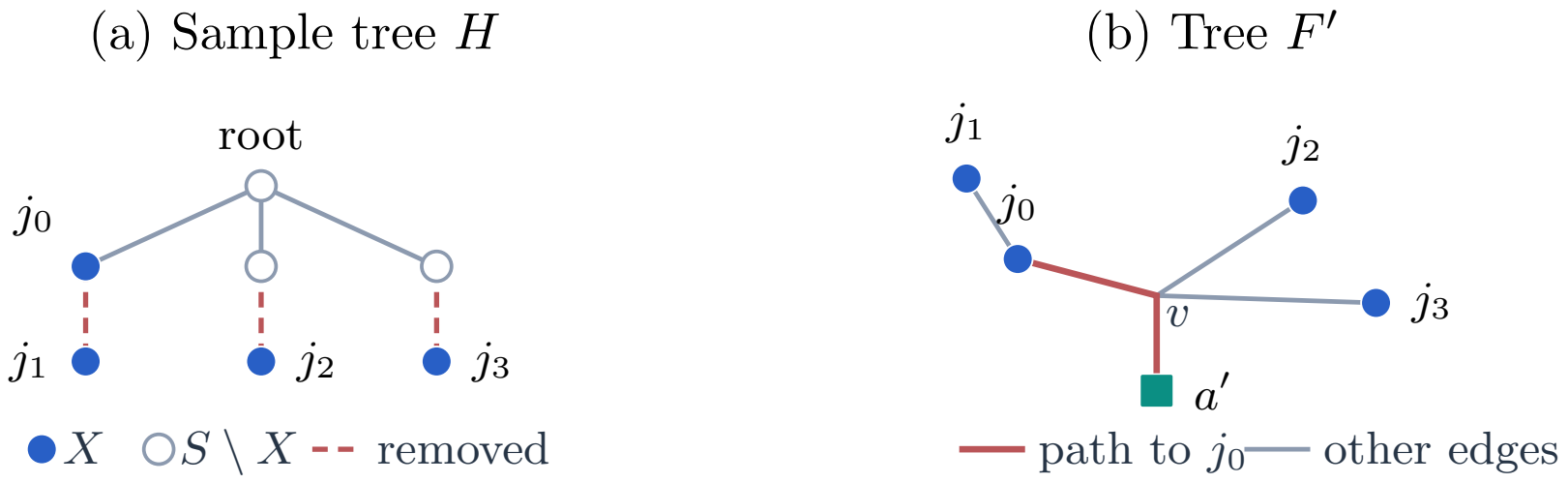
\begin{figure}[!t]
\centering
\caption{Comparison of $H$ and $F'$. In $F'$, the red path is $a'\to v\to j_0$, and the walk back is $j_0\to j_1\to j_0\to v\to j_2\to v\to j_3\to v\to a'$.}
\label{fig:buy-bound}
\begin{subfigure}[t]{.36\textwidth}
  \centering
  \caption{Sample tree $H$}
  \begin{tikzpicture}[x=1cm,y=1cm]
    \path[use as bounding box] (-.4,-.5) rectangle (4,2.2);
    \coordinate (root) at (1.55,1.6);
    \coordinate (h0) at (.35,1.05);
    \coordinate (hs2) at (1.55,1.05);
    \coordinate (hs3) at (2.75,1.05);
    \coordinate (h1) at (.35,.4);
    \coordinate (h2) at (1.55,.4);
    \coordinate (h3) at (2.75,.4);
    \draw[bccGray,line width=.9pt] (root)--(h0) (root)--(hs2) (root)--(hs3);
    \draw[bccRed,densely dashed,line width=1pt] (h0)--(h1) (hs2)--(h2) (hs3)--(h3);
    \node[circle,draw=bccGray,fill=white,line width=.7pt,minimum size=5.8pt,inner sep=0pt,label={[font=\footnotesize]above:root}] at (root) {};
    \node[bcc new representative,label={[font=\footnotesize]above left:$j_0$}] at (h0) {};
    \node[circle,draw=bccGray,fill=white,line width=.7pt,minimum size=5.8pt,inner sep=0pt] at (hs2) {};
    \node[circle,draw=bccGray,fill=white,line width=.7pt,minimum size=5.8pt,inner sep=0pt] at (hs3) {};
    \node[bcc new representative,label={[font=\footnotesize]left:$j_1$}] at (h1) {};
    \node[bcc new representative,label={[font=\footnotesize]right:$j_2$}] at (h2) {};
    \node[bcc new representative,label={[font=\footnotesize]right:$j_3$}] at (h3) {};
    \node[bcc new representative] at (.05,-.2) {};
    \node[bcc label,anchor=base west] at (.15,-.3) {$X$};
    \node[circle,draw=bccGray,fill=white,line width=.7pt,minimum size=5.8pt,inner sep=0pt] at (.85,-.2) {};
    \node[bcc label,anchor=base west] at (.95,-.3) {$S\setminus X$};
    \draw[bccRed,densely dashed,line width=1pt] (1.9,-.2)--(2.25,-.2);
    \node[bcc label,anchor=base west] at (2.3,-.3) {removed};
  \end{tikzpicture}
\end{subfigure}\hspace{.02\textwidth}\begin{subfigure}[t]{.36\textwidth}
  \centering
  \caption{Tree $F'$}
  \begin{tikzpicture}[x=1cm,y=1cm]
    \path[use as bounding box] (-.4,-.5) rectangle (4,2.2);
    \coordinate (f0) at (.45,1.1);
    \coordinate (fb) at (1.4,.85);
    \coordinate (fa) at (1.4,.2);
    \coordinate (f1) at (.1,1.65);
    \coordinate (f2) at (2.4,1.5);
    \coordinate (f3) at (2.9,.8);
    \draw[bccGray,line width=.9pt] (f0)--(f1) (fb)--(f2) (fb)--(f3);
    \draw[bccRed,line width=1.25pt,line cap=round] (f0)--(fb)--(fa);
    \node[bcc label,anchor=north west] at (1.42,.82) {$v$};
    \node[bcc new representative,label={[font=\footnotesize]above:$j_0$}] at (f0) {};
    \node[bcc new representative,label={[font=\footnotesize]above:$j_1$}] at (f1) {};
    \node[bcc new representative,label={[font=\footnotesize]above:$j_2$}] at (f2) {};
    \node[bcc new representative,label={[font=\footnotesize]right:$j_3$}] at (f3) {};
    \node[bcc facility,label={[font=\footnotesize]right:$a'$}] at (fa) {};
    \draw[bccRed,line width=1.25pt] (.05,-.2)--(.5,-.2);
    \node[bcc label,anchor=base west] at (.55,-.3) {path to $j_0$};
    \draw[bccGray,line width=.9pt] (2,-.2)--(2.45,-.2);
    \node[bcc label,anchor=base west] at (2.5,-.3) {other edges};
  \end{tikzpicture}
\end{subfigure}
\end{figure}
\begin{proof}
If $S=\varnothing$, then $P_M(O)=0$. Otherwise, let $T_S$ be the union of the paths in $T^*$ from sampled clients to their facilities, including paths of length zero. We show that $P_M(O)\le2Ml(T_S)$.

Consider a component $F'$ of $T_S$ with facility $a'$ and sampled clients $X$. Choose $j_0\in X$ whose path to the root of $H$ contains the fewest edges. Remove the parent edges of $X\setminus\{j_0\}$ from $H$. The component containing the root of $H$ contains $j_0$, since no ancestor of $j_0$ belongs to $X\setminus\{j_0\}$. Each other component is rooted at a client whose parent edge was removed. Thus any path through $X$ reconnects these components, and by optimality of $H$, the total length of the removed edges is at most the length of that path.

Walk from $a'$ to $j_0$ along their path in $F'$. On the way back to $a'$ along this path, traverse each edge of $F'$ outside the path once in each direction. The path from $a'$ to $j_0$ has length at least $l(j_0,O)$, and the walk back visits all clients in $X$. By shortcutting the walk back, we obtain a path through $X$ of no greater length. Together the two walks traverse each edge of $F'$ twice. An illustration of the comparison between $H$ and $F'$ and the two walks is shown in Figure~\ref{fig:buy-bound}. Hence
\[
 \sum_{j\in X}\min\{l(j,O),\tau_j\}\le l(j_0,O)+\sum_{j\in X\setminus\{j_0\}}\tau_j\le2l(F').
\]
Summing over the components of $T_S$ gives $P_M(O)\le2Ml(T_S)$.

For each edge $e\in E(T^*)$, let $J_e$ be the clients whose paths in $T^*$ use $e$, so $\sum_{j\in J_e}d_j=x_e$. By construction, $e\in T_S$ if and only if at least one client in $J_e$ is sampled. Thus, for $x_e<M$, the union bound and $p_j\le\frac{\theta d_j}{M}$ give $\Pr(e\in T_S)\le\sum_{j\in J_e}p_j\le\frac{\theta}{M}\sum_{j\in J_e}d_j=\frac{\theta x_e}{M}$. Since the edges with $x_e\ge M$ have total length $B^*$, we obtain $\mathbb E[l(T_S)]\le\frac{\theta R^*}{M}+B^*$, which proves the lemma.
\end{proof}

\subsection{Completing the Reduction}
\label{sec:network-design}
\label{sec:selection}
Fix constants $\alpha>1$ and $\theta>0$. For each threshold $M_i$ in \eqref{eq:rob-representation}, independently sample each client $j$ with probability $\min\{1,\frac{\theta d_j}{M_i}\}$, and let $S_i$ be the resulting sample. Construct a rooted MST on each nonempty $S_i$ as before. For each $i$, let $L_{M_i}(O)$ and $P_{M_i}(O)$ be the costs in \eqref{eq:sample-costs} for $S_i$ and its tree. Then, by \eqref{eq:merging-interface} and Lemma~\ref{lem:sample-construction}, the network cost is bounded by
\begin{equation}\label{eq:psi}
 \Psi(O)=\sum_{i\in[m]}w_i\bigl(f_1L_{M_i}(O)+f_2P_{M_i}(O)\bigr).
\end{equation}

\begin{lemma}\label{lem:network}
For any fixed nonempty $O$, there exists a polynomial-time algorithm that constructs a routing forest $T(O)$ with $C_g(\R_{T(O)})\le \Psi(O)$. Moreover, $\mathbb E[\Psi(O)]\le\Gamma(\alpha,\theta)\OPT_g(O)$, where $\Gamma(\alpha,\theta)=\max\{2f_1+2\theta f_2,\ \frac{f_1}{\theta}+2f_2\}$.
\end{lemma}
\begin{proof}
By Lemma~\ref{lem:sample-construction}, we construct a core for each threshold and combine them into a routing forest $T(O)$ by Lemma~\ref{lem:gp}. By \eqref{eq:merging-interface}, $C_g(\R_{T(O)})\le\Psi(O)$.
By Lemma~\ref{lem:unsplittable-opt}, there exists an optimal routing forest $T^*$ for $g$. 
For each threshold $M_i$, let $R_i^*$ and $B_i^*$ be the values of $R^*$ and $B^*$ for $T^*$ at that threshold. 
By Lemmas~\ref{lem:sample-rent} and \ref{lem:sample-buy}, $\mathbb E[f_1L_{M_i}(O)+f_2P_{M_i}(O)]\le(2f_1+2\theta f_2)R_i^*+(\frac{f_1}{\theta}+2f_2)M_iB_i^*\le\Gamma(\alpha,\theta)C_{M_i}(\R_{T^*})$. Thus,
\[
 \mathbb E[\Psi(O)]\le\Gamma(\alpha,\theta)\sum_{i\in[m]}w_iC_{M_i}(\R_{T^*})=\Gamma(\alpha,\theta)\OPT_g(O).
\]
Since $m$ is polynomial in the input size, the construction takes polynomial time.
\end{proof}

The bound $\Psi(O)$ also bounds the network cost for the CCFL-$K$. 
By Lemma~\ref{lem:cable-reduction}, $C_g(\R)\le2C_h(\R)$ for every routing $\R$, so $\OPT_g(O)\le2\OPT_h(O)$. Since $\R_{T(O)}$ is unsplittable, Lemma~\ref{lem:cable-reduction} implies that the load on each used edge $e$ can be covered by cables of one type at cost at most $l_e g(x_e(\R_{T(O)}))$. The total cable cost is therefore at most $C_g(\R_{T(O)})\le\Psi(O)$. Since $C_h(\R_{T(O)})$ is the minimum cable cost for this routing, Lemma~\ref{lem:network} yields
\begin{equation}\label{eq:network-bounds}
 C_h(\R_{T(O)})\le \Psi(O),\qquad \mathbb E[\Psi(O)]\le2\Gamma(\alpha,\theta)\OPT_h(O).
\end{equation}

Recall that in the WFLP, each client $j$ at a node $v_j$ has a weight $a_j>0$ and a penalty $a_jb_j$, where $b_j\ge0$. The total cost with facilities $O\subseteq U$ open is $\fee(O)+\sum_j a_j\min\{l(v_j,O),b_j\}$. Multiple clients may be located at the same node, and $O=\varnothing$ is allowed.

\begin{lemma}\label{lem:wflp-reduction}
For any $\rho\ge1$, a polynomial-time $\rho$-approximation for the WFLP yields a randomized polynomial-time $2\rho\Gamma(\alpha,\theta)$-approximation for the CCFL-$K$.
\end{lemma}
\begin{proof}
Let $\tau_{ij}$ denote the length of the parent edge of $j\in S_i$ in the MST on $S_i$, with $\tau_{ij}=\infty$ at the root.
By \eqref{eq:sample-costs} and \eqref{eq:psi}, we have
\begin{equation}\label{eq:separable-bound}
 \begin{aligned}
 \Psi(O)&=\sum_{j\in J}\psi_j(l(j,O)),\quad\text{where}\\
 \psi_j(x)&=f_1d_j\sum_{i\in[m]}w_i\min\{x,l(j,S_i)\}
 +f_2\sum_{i\in[m]:j\in S_i}w_iM_i\min\{x,\tau_{ij}\}.
 \end{aligned}
\end{equation}

Each term of $\Psi(O)$ is of the form $a\min\{l(j,O),b\}$, where $a$ and $b$ are fixed once the samples are chosen. If $b=\infty$, we replace it by $\max_{v\in U}l(j,v)$, which preserves the term for nonempty $O$. As in the reduction from concave connection costs \citep{conference:byrka:WAOA:21}, each nonzero term can be represented by a client at $j$ with weight $a$ and penalty $ab$: its connection or penalty cost is $\min\{al(j,O),ab\}$.

The resulting WFLP instance has at most $2m\size{J}$ clients and retains the original facilities and opening costs. For any nonempty $O$, its minimum cost with facilities $O$ open is $\fee(O)+\Psi(O)$. Let $O^*$ be the facility set of an optimal CCFL-$K$ solution, fixed before sampling. Apply the $\rho$-approximation to the WFLP instance; if it opens no facility, open a cheapest facility. Let $O$ be the resulting set. Opening a facility cannot increase the connection or penalty costs. Since $O^*$ is feasible for the WFLP and the added facility costs at most $\fee(O^*)$, we have 
\[
\mathbb E[\fee(O)+\Psi(O)\mid S_1,\ldots,S_m]\le\rho(\fee(O^*)+\Psi(O^*))+\fee(O^*).
\]

We then construct an unsplittable routing to the selected facilities $O$ as in Lemma~\ref{lem:network} and purchase cables as described before \eqref{eq:network-bounds}. Let $C$ be the total cost of the resulting CCFL-$K$ solution. Since its cable cost is at most $\Psi(O)$, taking expectations and applying \eqref{eq:network-bounds} yields
\[
 \mathbb E[C]\le(\rho+1)\fee(O^*)+2\rho\Gamma(\alpha,\theta)\OPT_h(O^*)\le2\rho\Gamma(\alpha,\theta)(\fee(O^*)+\OPT_h(O^*)),
\]
where the last inequality follows from $\rho\ge1$ and $\Gamma(\alpha,\theta)\ge1$. 
\end{proof}

\begin{theorem}\label{thm:ccflk}
The CCFL-$K$ admits a randomized polynomial-time $2\rho\Gamma(\alpha,\theta)$-approximation, where $\rho\le1.5$ and $\Gamma(\alpha,\theta)<58$, and thus $2\rho\Gamma(\alpha,\theta)<174$.
\end{theorem}
\begin{proof}
Recall that $\Gamma(\alpha,\theta)=\max\{2f_1+2\theta f_2,\frac{f_1}{\theta}+2f_2\}$. For fixed $\alpha$, we have $\min_{\theta>0}\Gamma(\alpha,\theta)=f_1+f_2+\sqrt{f_1^2+f_2^2}$. The minimum of this expression is attained at $\alpha\approx1.665$, with $\theta\approx0.692$. 
When $\alpha=1.66$ and $\theta=0.69$, we have $\Gamma(\alpha,\theta)<58$. 
Since the WFLP admits a $\rho$-approximation for some $\rho\le1.5$ \citep{conference:byrka:WAOA:21}, Lemma~\ref{lem:wflp-reduction} gives a ratio less than $2\rho\Gamma(\alpha,\theta)<174$.
\end{proof}

\section{Extensions}
\label{sec:extensions}

We extend the results to matroid constraints on the open facilities and to nondecreasing subadditive network cost functions.

\subsection{Matroid Constraints on Facilities}
\label{sec:budget}
Suppose the open facilities must form an independent set of a matroid $\mathcal M=(U,\mathcal I_{\mathcal M})$, where $\mathcal I_{\mathcal M}$ is a family of subsets of $U$. The family contains $\varnothing$ and satisfies two properties: if $X\in\mathcal I_{\mathcal M}$, every subset of $X$ is also in $\mathcal I_{\mathcal M}$; if $X,Y\in\mathcal I_{\mathcal M}$ and $\size{X}<\size{Y}$, then $X\cup\{i\}\in\mathcal I_{\mathcal M}$ for some $i\in Y\setminus X$. We assume that $\mathcal M$ has a nonempty independent set and that an independence oracle determines whether a given set belongs to $\mathcal I_{\mathcal M}$. For example, a limit of $B\in\mathbb Z_{>0}$ open facilities defines a uniform matroid. If $U$ is partitioned into regions $U_1,\ldots,U_q$ with limits $B_t\in\mathbb Z_{\ge0}$, the constraints $\size{O\cap U_t}\le B_t$ for $t\in[q]$ define a partition matroid~\citep{book:schrijver:BOOK:03}.

\begin{theorem}\label{thm:budget}
The CCFL-$K$ with a matroid constraint on the open facilities admits a randomized polynomial-time $2\rho\Gamma(\alpha,\theta)$-approximation, where $\rho=24$ and $\Gamma(\alpha,\theta)<58$, and thus $2\rho\Gamma(\alpha,\theta)<2784$.
\end{theorem}
\begin{proof}
We reduce the problem to the WFLP with the same matroid constraint on its open facilities. After sampling, construct the WFLP instance as in the proof of Lemma~\ref{lem:wflp-reduction}, retaining the original facilities and opening costs. For every nonempty independent set $O$, the minimum cost of this instance with facilities $O$ open is $\fee(O)+\Psi(O)$.

Let $O^*$ be the facility set of an optimal CCFL-$K$ solution, fixed before sampling. Apply the $24$-approximation of \citet{journal:swamy:TALG:16} to the constructed WFLP instance with the matroid constraint. If it opens no facility, open a cheapest facility $i$ with $\{i\}\in\mathcal I_{\mathcal M}$. Such a facility exists and satisfies $\fee_i\le\fee(O^*)$, since $O^*$ is a nonempty independent set. Denote the resulting nonempty independent set by $O$. Opening this facility cannot increase the connection and penalty costs, so
\[
 \mathbb E[\fee(O)+\Psi(O)\mid S_1,\ldots,S_m]\le24\bigl(\fee(O^*)+\Psi(O^*)\bigr)+\fee(O^*).
\]

We then construct an unsplittable routing to $O$ and purchase cables as in Section~\ref{sec:selection}. Let $C$ be the total cost of the resulting CCFL-$K$ solution. Its cable cost is at most $\Psi(O)$. Therefore, by \eqref{eq:network-bounds} and $\Gamma(\alpha,\theta)\ge1$, taking expectations yields
\begin{align*}
 \mathbb E[C]&\le\mathbb E[\fee(O)+\Psi(O)]\le25\fee(O^*)+24\mathbb E[\Psi(O^*)]\\
 &\le25\fee(O^*)+48\Gamma(\alpha,\theta)\OPT_h(O^*)\le48\Gamma(\alpha,\theta)\bigl(\fee(O^*)+\OPT_h(O^*)\bigr).
\end{align*}
Since $O$ is independent, the solution satisfies the matroid constraint.
\end{proof}

\subsection{Extension to Subadditive Costs}
We now extend the reduction to the BBFL, with and without a matroid constraint on the facilities.

An instance of the BBFL is $(G,l,U,J,d,\fee,h)$; compared with the CCFL-$K$, a common cost function $h:\mathbb{R}_{\ge0}\to\mathbb{R}_{\ge0}$ replaces the cable menu $\K$. As in \citet{conference:nematollahi:WAOA:26}, we assume that $h$ is nondecreasing and subadditive: $h(x+y)\le h(x)+h(y)$ for $x,y\ge0$. A routing $\R$ has network cost $C_h(\R)=\sum_{e\in E}l_eh(x_e(\R))$, and the objective is $\fee(O)+C_h(\R)$. An oracle evaluates $h$ at any $x\in\mathbb{Q}_{\ge0}$ in polynomial time, with $h(x)\in\mathbb{Q}_{\ge0}$. For a nonempty facility set $O$, let $\OPT_h(O)$ be the optimal network cost for routing the demands to $O$ in the splittable setting. 
Let $C_0=h(0)\sum_{e\in E}l_e$. If $h(D)=h(0)$, monotonicity implies that every routing has network cost $C_0$, so opening a cheapest feasible single facility is optimal. Hence we assume $h(D)>h(0)$.

As in Lemma~\ref{lem:cable-reduction}, we first construct a nondecreasing piecewise-linear concave cost $g$ on $[0,D]$ with $g(0)=0$.

\begin{lemma}\label{lem:subadd-reduction}
For any fixed $\varepsilon>0$, there exists a polynomial-time algorithm that constructs such a function $g$ with $h(0)+g(x)\le(2+\varepsilon)h(x)$ for $x\in[0,D]$ and $h(0)+g(x)\ge h(x)$ for $x\in[d_{\rm min},D]$.
\end{lemma}
\begin{proof}
We adapt the construction of \citet{journal:hajiaghayi:ALG:09}. Choose a fixed $a\in\mathbb{Q}$ with $a\in(1,1+\frac{\varepsilon}{2}]$ and let $Y=\{d_{\rm min}a^i:d_{\rm min}a^i<D,\ i\in\mathbb Z_{\ge0}\}\cup\{D\}$. Set $s=a\max_{y\in Y}\frac{h(y)-h(0)}{y}$ and $g(x)=\min\{sx,\min_{y\in Y}(h(y)(1+\frac{x}{y})-h(0))\}$. Since $h(y)\ge h(0)$ for every $y\in Y$, the function $g$ is nondecreasing, piecewise linear, and concave, with $g(0)=0$.

For $x\in[d_{\rm min},D]$, the smallest $y\in Y$ with $y\ge x$ satisfies $y\le ax$, so $h(0)+sx\ge h(0)+\frac{ax}{y}(h(y)-h(0))\ge h(x)$. By monotonicity and subadditivity, $h(x)\le\ceil{\frac{x}{y}}h(y)\le(1+\frac{x}{y})h(y)$ for every $y\in Y$; together with the preceding bound, this implies $h(0)+g(x)\ge h(x)$. The largest $y\in Y$ with $y\le x$ satisfies $x\le ay$, and hence $h(0)+g(x)\le(1+a)h(y)\le(2+\varepsilon)h(x)$.

For $x\in(0,d_{\rm min})$, we have $h(y)\le(1+\frac{y}{x})h(x)$ for every $y\in Y$. Since $h(x)\ge h(0)$ and $x\le y$, it follows that $\frac{x}{y}(h(y)-h(0))\le h(x)+\frac{x}{y}(h(x)-h(0))\le2h(x)-h(0)$. Thus $h(0)+g(x)\le h(0)+sx\le h(0)+a(2h(x)-h(0))\le(2+\varepsilon)h(x)$. 
At $x=0$, the bound follows from $g(0)=0$. Since $\size{Y}\le1+\ceil{\log_a\frac{D}{d_{\rm min}}}$, the construction takes polynomial time for fixed $\varepsilon$.
\end{proof}

\begin{theorem}
For any fixed $\varepsilon>0$, the BBFL admits a randomized polynomial-time $(2\rho\Gamma(\alpha,\theta)+\varepsilon)$-approximation, where $\rho\le1.5$ and $\Gamma(\alpha,\theta)<58$, and thus $2\rho\Gamma(\alpha,\theta)+\varepsilon<174+\varepsilon$. With a matroid constraint on the open facilities, the same guarantee holds with $\rho=24$, and thus $2\rho\Gamma(\alpha,\theta)+\varepsilon<2784+\varepsilon$.
\end{theorem}
\begin{proof}
By Lemma~\ref{lem:subadd-reduction}, $C_0+C_g(\R)\le(2+\varepsilon)C_h(\R)$ for every routing $\R$. Since the routing $\R_{T(O)}$ constructed in Lemma~\ref{lem:network} is unsplittable, each edge load $x_e=x_e(\R_{T(O)})$ is either zero or at least $d_{\rm min}$. By Lemma~\ref{lem:subadd-reduction} and $g(0)=0$, we have $h(x_e)\le h(0)+g(x_e)$ for every $e\in E$. Thus $C_h(\R_{T(O)})\le C_0+C_g(\R_{T(O)})\le C_0+\Psi(O)$. For any fixed nonempty feasible facility set $O^*$ and splittable routing $\R^*$ to $O^*$, Lemma~\ref{lem:network} implies $\mathbb E[\Psi(O^*)]\le\Gamma(\alpha,\theta)\OPT_g(O^*)\le\Gamma(\alpha,\theta)C_g(\R^*)\le\Gamma(\alpha,\theta)((2+\varepsilon)C_h(\R^*)-C_0)$. As in the proofs of Lemma~\ref{lem:wflp-reduction} and Theorem~\ref{thm:budget}, the facility selection bounds therefore yield
\begin{align*}
 \mathbb E[\fee(O)+C_h(\R_{T(O)})]&\le(\rho+1)\fee(O^*)+\rho\Gamma(\alpha,\theta)((2+\varepsilon)C_h(\R^*)-C_0)+C_0\\
 &\le(2+\varepsilon)\rho\Gamma(\alpha,\theta)(\fee(O^*)+C_h(\R^*)),
\end{align*}
where the last inequality uses $\rho\Gamma(\alpha,\theta)\ge1$ and $\rho+1\le(2+\varepsilon)\rho\Gamma(\alpha,\theta)$. Replacing $\varepsilon$ by $\frac{\varepsilon}{\rho\Gamma(\alpha,\theta)}$ proves the theorem.
\end{proof}

\section{Omitted Proofs}\label{sec:omitted}

We now present the omitted proofs.

\subsection{Proof of Lemma~\ref{lem:unsplittable-opt}}\label{app:unsplittable-opt}
\begingroup
\def\thelemma{\ref{lem:unsplittable-opt}}
\begin{lemma}[\citealp{conference:andrews:FOCS:98}]
For any fixed nonempty set of open facilities and any nondecreasing concave cost function $g$ with $g(0)=0$, the minimum network cost can be attained by an unsplittable routing on a forest with one facility per component, even when demands are allowed to be split.
\end{lemma}
\endgroup
\begin{proof}
Consider an optimal splittable routing in which each path ends at the first open facility it reaches. By canceling demand routed in opposite directions and around directed cycles, we obtain a routing of no greater cost in which each edge is used in one direction and there is no directed cycle.

If the used edges contain an undirected cycle or a path between two open facilities with no other open facility on it, choose a direction along it. Increase the loads on edges directed along the cycle or path by $t$ and decrease the other loads by $t$. This preserves the difference between the demand leaving and entering each node that is not an open facility. The cycle cannot have all edges directed the same way. On a path between two facilities, the first and last edges carry demand toward their respective facilities, since every routing path ends at its first open facility. Some edges therefore carry demand along the chosen direction and others against it. We can increase or decrease $t$ from zero until an edge load becomes zero. By concavity, at least one of these two choices does not increase the cost. Each step removes an edge, so repetition yields a forest with one facility per component, where each client has a unique path to a facility.
\end{proof}

\subsection{Proof of Lemma~\ref{lem:sample-rent}}\label{app:sample-rent}
\begingroup
\def\thelemma{\ref{lem:sample-rent}}
\begin{lemma}[Rent bound]
It holds that $\mathbb E[L_M(O)]\le 2R^*+\frac{MB^*}{\theta}$.
\end{lemma}
\endgroup
\begin{proof}
For the analysis, let $\eta=\frac{1}{n}$ for a sufficiently large integer $n$, so that $p=\frac{\theta\eta}{M}<1$. Since demands are integral, each $d_j$ can be split into $\frac{d_j}{\eta}$ units of size $\eta$. For each component of $T^*$, list its demand units in depth-first order from its facility, keeping the units of each client consecutive. Let $r$ be the number of units in the component, and add $r$ positions representing its facility at each end of the list so that every original unit has at least $r$ positions on either side.

To couple the client sampling with this list, mark each position independently with probability $p$. The probability that client $j$ has a marked unit is $\pi_j=1-(1-p)^{d_j/\eta}\le p_j$. Include all such clients in $S$ and independently include each remaining client $j$ with probability $\frac{p_j-\pi_j}{1-\pi_j}$. Each client is then sampled independently with probability $\pi_j+(1-\pi_j)\frac{p_j-\pi_j}{1-\pi_j}=p_j$.

We now upper bound $L_M(O)$ by routing each original unit in $T^*$ to a sampled client or its facility. Specifically, each original unit chooses the nearest marked position within $r$ steps on either side, including its own position and breaking ties to the right. If none exists, it chooses the position $r$ steps to its right, which represents the facility. Every chosen position represents either a sampled client in $S$ or the facility in $O$, so each original unit $a$ of client $j$ selects a node $v_a\in O\cup S$. Let $P_a$ be the path from $j$ to $v_a$ in $T^*$, and let $y_e$ be the total demand of units whose paths use edge $e$. Since $\min\{l(j,O),l(j,S)\}\le l(j,v_a)\le l(P_a)$, we have $L_M(O)\le\eta\sum_al(P_a)=\sum_{e\in E(T^*)}l_ey_e$.

To bound $\mathbb E[y_e]$, we first examine how far each unit moves along the list.
Let $Z_a$ be the number of positions moved by unit $a$, positive for a move to the right and negative for a move to the left. In each component, these random variables have the same distribution, denoted by $Z$, since every original unit has at least $r$ positions on each side and all positions are marked independently with probability $p$. For $t\in[r]$, we have $\Pr(|Z|\ge t)=(1-p)^{2t-1}$ because the $2t-1$ positions within fewer than $t$ steps must be unmarked. Hence $\mathbb E[|Z|]=\sum_{t=1}^r(1-p)^{2t-1}\le\frac{1-p}{p(2-p)}\le\frac{1}{2p}$.

We next bound $\mathbb E[y_e]$ for a fixed edge $e\in E(T^*)$. The units below $e$ occupy a consecutive set $I_e$ of $\frac{x_e}{\eta}$ positions. For each unit $a$ in the component of $e$ and integer $k\in[-r,r]$, let $b_{a,e}(k)=1$ if the path from its client to the node represented by the position $k$ steps from $a$ uses $e$, and let $b_{a,e}(k)=0$ otherwise. Set $N_e(k)=\sum_ab_{a,e}(k)$. A unit's path uses $e$ if and only if exactly one of its original and new positions lies in $I_e$. If every unit moves $k$ positions, at most $\min\{|k|,\frac{x_e}{\eta}\}$ units leave $I_e$, and at most as many enter it. Thus $N_e(k)\le2\min\{|k|,\frac{x_e}{\eta}\}$. Since $y_e=\eta\sum_ab_{a,e}(Z_a)$ and the $Z_a$ have the same distribution, linearity of expectation gives
\begin{align*}
\mathbb E[y_e]&=\eta\sum_a\sum_{k=-r}^r\Pr(Z_a=k)b_{a,e}(k)=\eta\sum_{k=-r}^r\Pr(Z=k)N_e(k)\\
&\le2\eta\mathbb E\lrB{\min\lrC{|Z|,\frac{x_e}{\eta}}}\le\min\lrC{\frac{M}{\theta},2x_e}.
\end{align*}
Summing over the edges of $T^*$ yields $\mathbb E[L_M(O)]\le\sum_{e\in E(T^*)}l_e\min\{2x_e,\frac{M}{\theta}\}\le2R^*+\frac{MB^*}{\theta}$.
\end{proof}

\section*{Acknowledgement}
OpenAI's ChatGPT (GPT-6 Pro) was used for research exploration, proof checking, and manuscript preparation.
The authors independently verified the results, reorganized the paper's structure, rewrote the manuscript, and take full responsibility for its content.

\bibliographystyle{apalike}
\bibliography{BCCFLK}
\end{document}